\documentclass[lettersize,journal]{IEEEtran}
\usepackage{amsmath,amsfonts}
\usepackage{algorithmic}
\usepackage{algorithm}
\usepackage{array}
\usepackage[caption=false,font=normalsize,labelfont=sf,textfont=sf]{subfig}
\usepackage{textcomp}
\usepackage{stfloats}
\usepackage{url}
\usepackage{verbatim}
\usepackage{graphicx}
\usepackage{cite}
\usepackage{multirow} % 自己加的——用于合并 Emotion 列的单元格
\usepackage{booktabs} % 自己加的——用于生成更美观的横线（可选，但推荐）
\begin{document}

\title{From Perception to Function: The Proximity of Robotic Social Emotion Expressions to Humans}
\author{
Xiang~Ma\textsuperscript{1},
Enmeng~Lu\textsuperscript{2,3,4},
Wenzhao~Sun\textsuperscript{1},
Ruida~Zhu\textsuperscript{5},
Feifei~Zhao\textsuperscript{2,3,4},
Ruolei~Gu\textsuperscript{6,7},
Yi~Zeng\textsuperscript{2,3,4,8},
and~Chao~Liu\textsuperscript{1,4}%
\thanks{\textsuperscript{1}State Key Laboratory of Cognitive Neuroscience and Learning and IDG/McGovern Institute for Brain Research, Beijing Normal University, Beijing, China.}%
\thanks{\textsuperscript{2}Brain-inspired Cognitive AI Lab, Institute of Automation, Chinese Academy of Sciences, Beijing, China.}%
\thanks{\textsuperscript{3}Beijing Institute of AI Safety and Governance, Beijing, China.}%
\thanks{\textsuperscript{4}Beijing Key Laboratory of Safe AI and Superalignment, Beijing, China.}%
\thanks{\textsuperscript{5}Department of Psychology, Sun Yat-sen University, Guangzhou, China.}%
\thanks{\textsuperscript{6}State Key Laboratory of Cognitive Science and Mental Health, Institute of Psychology, Chinese Academy of Sciences, Beijing, China.}%
\thanks{\textsuperscript{7}Department of Psychology, University of Chinese Academy of Sciences, Beijing, China.}%
\thanks{\textsuperscript{8}University of Chinese Academy of Sciences, Beijing, China.}%
\thanks{Xiang Ma and Enmeng Lu contributed equally to this work.}%
\thanks{Corresponding authors: Ruolei Gu (gurl@psych.ac.cn), Yi Zeng (yi.zeng@ia.ac.cn), and Chao Liu (liuchao@bnu.edu.cn).}
}

% The paper headers
%\markboth{Journal of \LaTeX\ Class Files,~Vol.~14, No.~8, August~2021}%
%{Shell \MakeLowercase{\textit{et al.}}: A Sample Article Using IEEEtran.cls for IEEE Journals}

%\IEEEpubid{0000--0000/00\$00.00~\copyright~2021 IEEE} 
% Remember, if you use this you must call \IEEEpubidadjcol in the second
% column for its text to clear the IEEEpubid mark.

\maketitle

\begin{abstract}
Robotic social emotion expressions are essential for fostering meaningful human–robot interaction, yet their generation and evaluation remain challenging. Previous research has primarily relied on facial modalities and surface resemblance to human affect, overlooking the role of bodily dynamics and the need to assess social functionality. Across three studies, we combined facial and bodily movements to create a novel video database of robotic and human social emotion expressions and systematically examined their perceptual recognizability and functional effects. The results showed that robotic social emotions were perceptually identifiable at levels comparable to human expressions and, crucially, could elicit human-like behavioral responses in a trust-based interaction task. However, participants reported lower explicit trust toward robots, suggesting residual social cognitive biases despite functional equivalence. Together, these findings advance a dual perspective on robotic social emotion expressions—highlighting the importance of multimodal generation for naturalistic expressiveness and social functionality as a critical evaluative criterion. By integrating perceptual and functional criteria, this work may help bridge the emotional gap between humans and artificial agents, paving the way for more socially cohesive human–AI relationships.
\end{abstract}


\section{Introduction}
\IEEEPARstart{T}{he} rapid advancement and widespread integration of artificial intelligence technologies are increasingly embedding robots into everyday human life. Social robots, in particular, are expected to demonstrate a degree of social expressiveness to engage meaningfully with humans, especially when occupying complex social roles (e.g., collaborative partners or family companions). Within the domain of robotic social expression, emotional communication constitutes a critical dimension. Fundamentally, such robotic expressions are simulations of human affective displays  \cite{{breazeal2003,cardenas2024}}. 

Although most prior work on robotic emotion simulation has focused on basic emotions (e.g., happiness, sadness, fear, anger) \cite{stockhomburg2022,costa2013,hong2020}, the simulation of social emotions (e.g., pride, shame, and guilt) may be even more critical for enabling robots to integrate effectively into human societies. However, designing credible expressions of social emotion for robots remains a substantial challenge  \cite{cardenas2024,rawal2022}. Unlike basic emotions—which are relatively well-characterized in psychology—the interpretation of social emotions depends strongly on nuanced social contexts and interpersonal dynamics, making them difficult to formalize computationally and to evaluate in terms of their social effects \cite{hieida2022}. To address the challenges complicating the modeling and implementation of social emotions in robotic systems, the present research aimed to tackle two key questions: (a) how to generate more naturalistic robotic expressions of social emotions, and (b) how to rigorously evaluate whether such expressions successfully simulate human counterparts.

First, previous research on robotic emotional expression has primarily emphasized facial modalities for simulating affective states, whereas the role of bodily movement and dynamic coordination in conveying complex social emotions has been less systematically explored \cite{hieida2022,churamani2020}. While facially driven approaches have proven effective for displaying basic emotions, they may lack the embodied dynamics and contextual sensitivity required to convey socially embedded emotions \cite{stockhomburg2022}. Yet, human social emotions are typically expressed through integrated facial and bodily cues that jointly communicate relational meanings \cite{kennedy2001}. Empirical evidence shows that body movements systematically map onto affective dimensions such as valence and arousal \cite{marmpena2018}, underscoring the importance of full-body expressivity for socially nuanced emotional communication. Indeed, recent research has demonstrated that purposefully designed robotic body movements enhance human recognition of affective states \cite{gao2024} and that multimodal behaviors integrating facial and bodily channels increase perceived emotional intensity and recognition accuracy \cite{fiorini2024}. Thus, to more closely approximate human-like expressiveness, the present research combined facial expressions with context-appropriate bodily gestures to generate robotic social emotions, thereby enhancing their potential for naturalistic social communication.

The second question concerns how to evaluate whether robotic expressions truly function as social emotions. Social emotions are best understood not merely as internal affective states, but as evolved mechanisms for regulating interpersonal relationships \cite{yu2024,keltner2001}. For instance, expressions of gratitude promote cooperation and strengthen social bonds \cite{sznycer2021}. Building on this functional perspective, we propose that the success of robotic social emotion expressions should be evaluated at two complementary levels: (a) their perceptual recognizability to human observers, and (b) their capacity to elicit social effects comparable to their human-generated counterparts. In other words, evaluating robotic social emotion expressions requires considering not only how accurately they are recognized, but also how effectively they shape human social behavior. Although methods for assessing perceptual recognizability have been well established \cite{cardenas2024,mccoll2014,cabibihan2012}, systematic empirical assessments of social functionality—whether robotic emotions can produce human-like social consequences—remain scarce \cite{stockhomburg2022,hieida2022}.

To bridge this gap, we adopted the classic dictator game (DG) paradigm \cite{eckel1996}, in which participants interact with a partner—either a human or a robot. Prior to the DG, our experimental design introduced a collaborative quiz task between the participant and their partner, during which the partner expressed context-appropriate emotions (e.g., gratitude when the participant answered correctly or guilt when the partner made an error). Previous studies have shown that such emotional feedback can significantly shape interpersonal dynamics and influence subsequent trust behavior \cite{scarantino2022,campellone2013}. To systematically compare the social impact of robotic versus human emotional expressions, we incorporated both objective (monetary allocations in the DG) and subjective measures (self-reported trust and willingness to cooperate). This design enables a comprehensive evaluation of the extent to which robotic emotional expressions approximate human-like social functioning in trust-related contexts see also.\cite{chang2015}

In short, by integrating a novel generation approach that combines facial and bodily expressions with a two-level evaluation framework linking perceptual recognition to measurable social effects, the current series of studies investigates how closely robotic social emotions can approximate those of humans. We predicted that if robotic emotional expressions are perceptually recognizable at levels comparable to human expressions, they would also exert comparable influences on trust-related decision-making behavior. To test this, we conducted three studies: Study 1 compiled a set of emotional expression videos from both human models and a humanoid robot; Study 2 evaluated the recognizability and perceptual validity of these videos; finally, Study 3 embedded the emotional expressions into an interactive DG paradigm to examine their impact on participants’ social decision-making behavior.

\section{Study 1: Emotional Video Stimulus Compilation\\ }
{Study 1 aimed to construct a set of emotional video stimuli for subsequent studies and to establish a basis for the comparability between human and robotic emotional expressions. Specifically, we first recorded and compiled a set of social emotional expression videos performed by human actors. Based on features of these human emotional videos, we then designed and recorded corresponding robotic emotional expression videos.}.

\subsection{Human Video Compilation}
\subsubsection {Participants}
We recruited 34 college students to record emotional video clips (19 males, 15 females; Mage = 22.03, SDage = 3.10). These participants were recruited through posters in universities and completed the task in the laboratory. None of the participants reported a history of mental illness. All participants provided written informed consent prior to the experiment and received monetary compensation for their participation. The study protocol was reviewed and approved by the Ethics Committee of Beijing Normal University.

\subsubsection {Human video recording}
Emotional video stimuli were recorded in a quiet laboratory room to avoid interruptions or disturbances. Videos were filmed against a plain white wall using a Sony HDR-SR12 camera mounted on a tripod. The camera was positioned approximately 1.5 m from the participant at face height, and its settings—including white balance, exposure, and focal length—were kept constant across participants to minimize technical variability.

Participants were instructed in advance to wear light or no makeup on the recording day. Upon arrival, they were asked to change into a uniform black long-sleeve T-shirt, remove accessories such as necklaces and earrings, and adjust their hairstyle to ensure their facial features were clearly visible. After preparation, participants were instructed to perform eight emotions: guilt, shame, gratitude, pride, envy, embarrassment, happiness, and neutrality. To facilitate participants’ natural expression of each target emotion, three complementary methods were applied sequentially to each participant prior to recording: (a) recall or imagination of personal experiences (e.g., imagining winning first place in a competition or receiving a major honor to elicit pride); (b) presentation of prototypical facial expressions and descriptive features of the target emotion \cite{tracy2009}; and (c) viewing of emotion-inducing film clips that have been validated in previous research \cite{hu2017,schaumberg2022}.
Participants were then seated in front of the camera and performed the target emotion through facial expressions and upper-body movements without verbal expressions. After finishing one recording, participants rested briefly before preparing for the next emotion. For each emotion, several clips (approximately 10 seconds each) were recorded.

\subsubsection {Human video processing}
After the recording sessions, multiple video clips were collected from each human model (i.e., each human participant serving as an emotion actor) for every emotion. A single clip was subsequently selected for each participant and emotion based on the naturalness and clarity of the expression. Consequently, each human model retained a final set of eight emotional videos, yielding a total of 272 human emotional videos. To standardize the video materials, all selected clips were trimmed to a duration of 5 seconds to ensure both the integrity of the emotional expressions and consistency across videos.

\subsection{Robot Video Compilation}
We employed an iCub humanoid robot to implement robotic social emotions. The iCub is a highly articulated humanoid platform with flexible facial expressiveness \cite{natale2017}.

To closely approximate human-like emotional expressions and bodily movements, we controlled a total of 42 degrees of freedom (DoFs) in the whole-body expression experiments. These included joints in the torso, both arms and hands, head, eyes, and an additional eyelid actuator, together with facial light-emitting diodes (LEDs) for the eyebrows and mouth. The robot’s joints were directly controlled through the YARP (Yet Another Robot Platform) middleware, which provides modular interfaces for low-level motor control and sensor communication \cite{metta2006}. Based on this framework, we manually designed and implemented a set of predefined configurations linking facial expressions with specific joint position targets, enabling coordinated full-body movements for each intended emotion.

In contrast to prior approaches that expressed emotions on the iCub robot primarily through facial modalities\cite{churamani2020} our experiments referenced human facial expression exemplars and incorporated both bodily gestures (e.g., crossing arms, placing hands on hips, leaning backward, head turning) and facial expressions (e.g., squinting, widening the eyes, raising eyebrows, opening the mouth, pouting). By manually scripting sequences of coordinated action–expression transitions, we enabled the robot to display social emotions in a more human-like manner.

\begin{figure}[!t]
  \centering
  \includegraphics[width=2.5in]{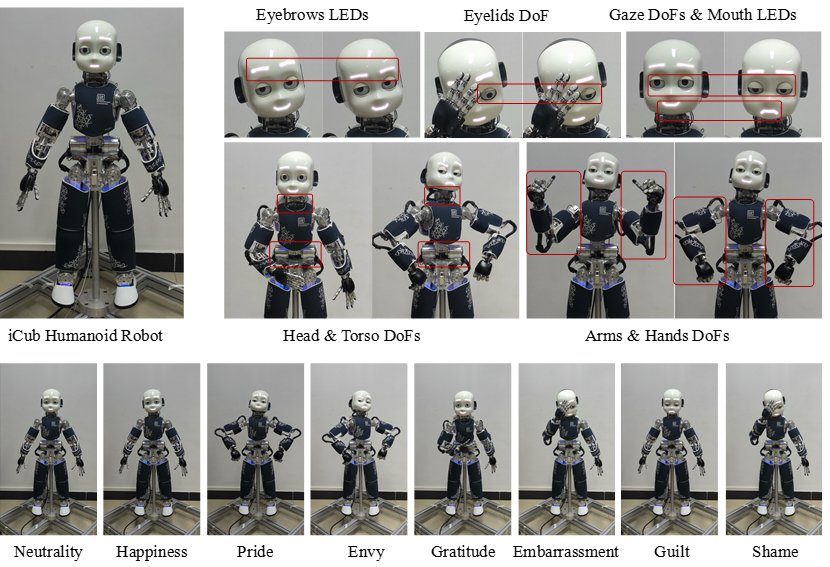}
  \caption{Emotional expression features of the iCub robot. Controlled degrees of freedom (DoFs) and facial light-emitting diodes (LEDs) of the iCub humanoid robot, illustrating the eight performed emotions.}
  \label{Figure 1}
\end{figure}

Regarding the use of color in robot emotional expression, prior research has demonstrated that a robot’s light color can convey affective emotions \cite{terada2012}. Therefore, we recorded a white-light version to avoid potential color effects. However, because white light may be visually indistinct against the robot’s white shell, and following previous literature \cite{belkaid2021}, we additionally recorded a red-light version.

\subsection{Final Emotional Video Set}
In sum, we obtained emotional expression videos from 34 human models and two robot models (recorded in two color versions) across eight emotional categories. The human models were sequentially numbered 1–34 according to their recording order, whereas the robot models were assigned numbers 35 (white version) and 36 (red version). These videos served as the stimulus set for the subsequent studies and analyses.

\section{Study 2: Emotional Video Material Evaluation \\ }
{In Study 1, we recorded a set of emotional expression videos comprising two robot models and 34 human models, each depicting eight emotions. To examine the effectiveness of these emotional videos, we employed two complementary evaluation methods in Study 2.}

\subsection{Participants}

Given the large number of emotional videos, we divided them into two sets to avoid mental fatigue. Each set comprised 18 models across eight emotions. Participants could choose to evaluate either one set or both sets. For those completing two sets of evaluations, the interval between sessions was at least 12 hours. For those completing only one set, their data were combined with data from participants of the same gender to obtain comprehensive evaluation data for the videos.

In Study 2a, we recruited 43 participants (19 males, 23 females; \textit{M}\textsubscript{age }= 25.10, \textit{SD}\textsubscript{age} = 1.78). Among them, 37 participants completed two sets of evaluations, whereas the remaining participants completed only one set.

In Study 2b, we recruited 64 participants (24 males, 40 females; \textit{M}\textsubscript{age }= 25.83, \textit{SD}\textsubscript{age} = 4.61). Among these, 7 participants completed two sets of evaluations, while the remaining participants completed only one set. Two participants were excluded from subsequent analyses due to excessive missing data, with 162 trials missing (12.5\%) for one participant and 422 trials missing (32.56\%) for another, leaving 35 valid cases for the first set and 34 valid cases for the second set.

Before the experiment began, all participants were fully informed about the study and provided written informed consent. Upon completion of the experiment, participants received appropriate compensation. The study protocol was reviewed and approved by the Ethics Committee of Beijing Normal University.

\subsection{Procedure}
In Study 2a, as mentioned above, all 288 videos were divided into two sets. Participants only completed one set at a time. In each set, after evaluating 72 videos, participants took a short break before continuing with the remaining 72 videos. The evaluation for each video involved two components: emotion-type selection and arousal rating. For each video, participants watched it once and viewed eight emotion labels (i.e., guilt, shame, gratitude, pride, envy, embarrassment, happiness, and neutrality) beneath the video during playback. When the video ended, they selected the emotion label they believed best matched the video. They then rated the arousal level on a 9-point scale, with higher values indicating stronger arousal.

It is important to note that in Study 2a, each video was played only once and was not visible during the arousal-rating phase, requiring participants to rate arousal based on memory. Additionally, for emotion categorization, participants were instructed to select a single label from eight options. This design had several limitations. First, restricting participants to a single viewing required subsequent judgments to rely on memory, which may have compromised the accuracy of their ratings due to memory decay. Second, although forced-choice methods are commonly used in the assessment of basic facial emotions, they might be less suitable for evaluating social emotions, given the complexity and mixed nature of these emotions \cite{ekman1976,tottenham2009}. To address these issues, the experimental design was revised in Study 2b.

The procedure for Study 2b was similar to that of Study 2a, except for two key differences. First, unlike Study 2a, where each video was presented only once, participants in Study 2b were allowed to replay the videos if needed, and the playback window remained visible during the arousal rating. Second, in the emotion-type evaluation, participants did not simply choose one label. Instead, they rated all eight emotion labels on a 5-point scale, with higher values indicating stronger alignment between the video and the corresponding emotion label (Fig. 2).

\begin{figure}[!t]
  \centering
  \includegraphics[width=\linewidth]{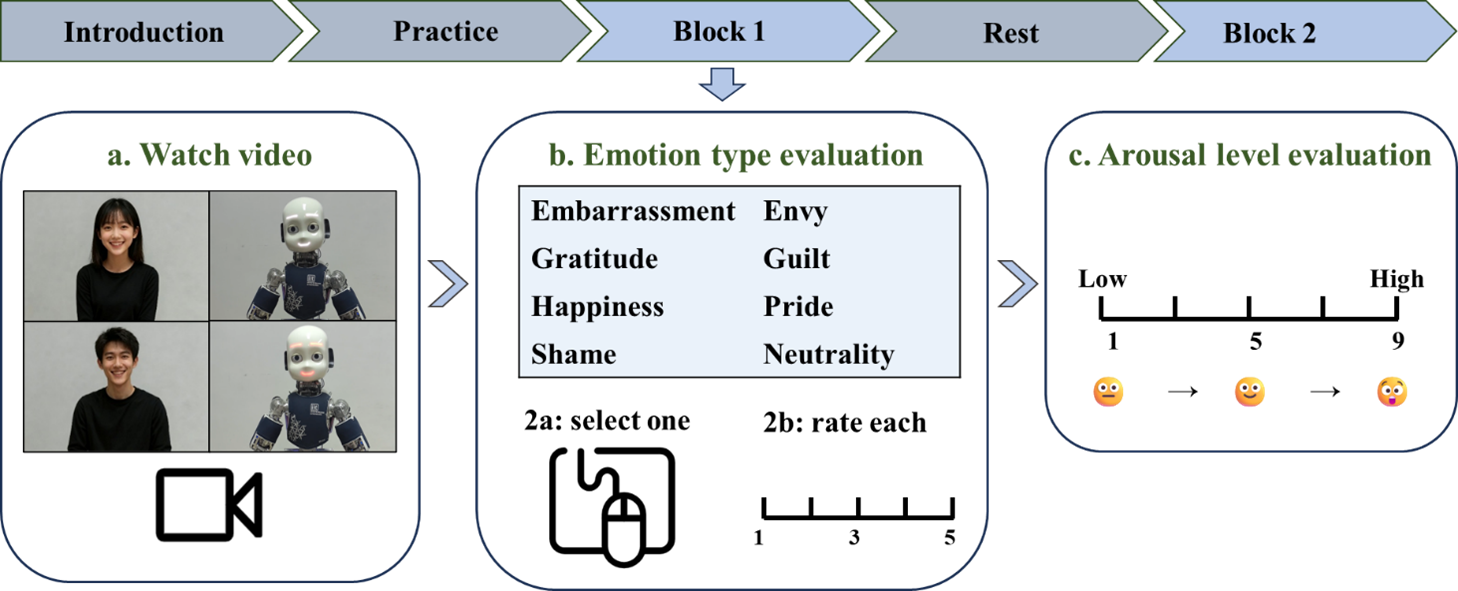}
\caption{Experimental procedure of Studies 2a and 2b. For privacy concerns, all human portraits in this figure were generated by Doubao AI (\protect\url{https://www.doubao.com/}).}

  \label{Figure 2}
\end{figure}

\subsection{Results}
\subsubsection {Recognition accuracy and arousal Ratings}
Results were evaluated along two dimensions: emotion type and arousal level.

For emotion-type judgments, in Study 2a, accuracy was calculated as the proportion of participants selecting the label matching the intended emotion. Emotion videos with accuracy above 50\% were considered effective and reliably recognized. In Study 2b, each video’s performance was determined by computing the mean rating across the eight emotion labels. A video was considered effective if its intended emotion received the highest mean score, indicating accurate recognition. Applying these criteria, we evaluated the recognition performance of each model. In Study 2a, Models 3, 5, 15, 20, 22, 23, 26, 28, 31, 33, 34, and 36 were accurately recognized in seven emotions, suggesting relatively strong performance. In Study 2b, Models 5, 9, 10, 14, 18, 20, 21, 22, 23, 25, 26, 28, 29, 31, 32, 33, 34, 35, and 36 performed well overall, with Models 20, 22, 28, 31, and 36 being correctly recognized across all eight emotions (see Supplementary Table 1 for detailed results). Considering the combined results of the two studies, Models 20, 22, 23, 26, 28, 31, 33, 34, and 36 demonstrated consistently high recognition performance. Specifically, Models 20, 22, 26, 28, 31, and 33 depicted female human models, Models 23 and 34 depicted male human models, and Model 36 corresponded to the red version of the robot.

Based on these findings, we selected a subset of emotional expression videos for use in Study 3. Specifically, Models 22 and 28 were chosen as female representations, and Models 23 and 34 as male representations. Although Robot Model 35 was correctly recognized in only six emotions overall, it was accurately identified in all four emotion categories relevant to Study 3 (gratitude, guilt, happiness, and neutral) and was therefore included, along with Robot Model 36. The detailed performance data of these six selected models, as assessed in Study 2a and Study 2b, are presented in Figs. 3(c) and 3(d).

\begin{figure*}[!t]
  \centering
  \includegraphics[width=\textwidth]{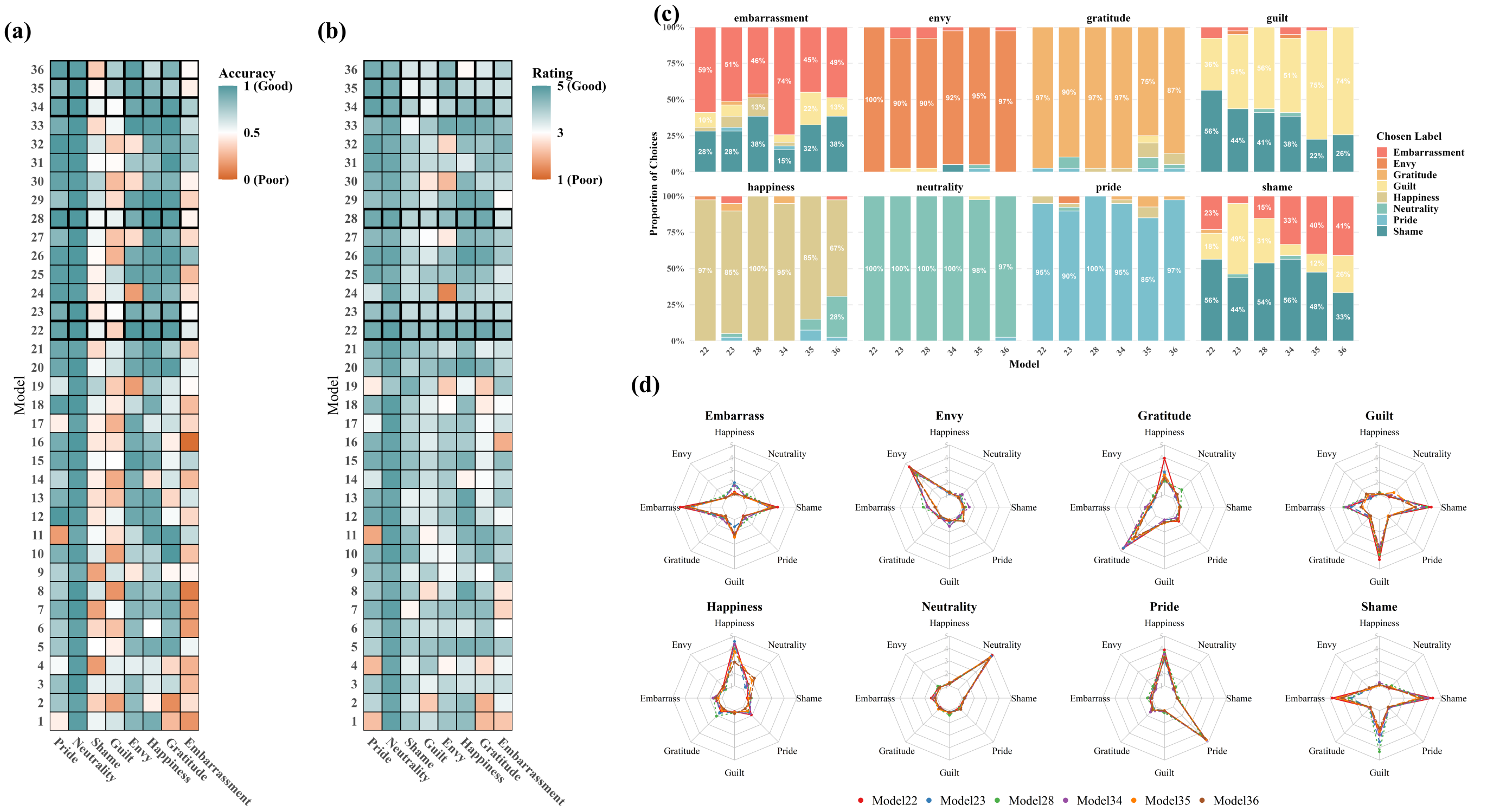}
  \caption{Accuracy results for Studies 2a and 2b. a. the performance of 36 models in Studies 2a. Color denotes accuracy rates by video. b. the performance of 36 models in Studies 2b. Color denotes average scores on the correct labels. Models outlined with a thick black line represent six models used in Study 3. c. the detailed performance of the six models in Study 2a. Each stacked bar graph corresponds to a specific emotion, with each bar representing the evaluation results of one model; different colors within the bars indicate the proportion of selections for the corresponding emotion. d. the detailed performance of the six models in Study 2b. Each radar chart corresponds to a specific emotion, and each line represents the distribution of scores across eight emotion labels for one model.}
  \label{Figure 3}
\end{figure*}

After examining differences in emotion-type judgments across models, we next investigated how these judgments varied across emotions using representational similarity analysis (RSA) with cosine distance. RSA is a multivariate, pattern-based method that goes beyond mean-level accuracy comparisons, capturing the relational structure among emotions and enabling direct comparison of these structures across human and robotic expressions \cite{devereux2013}. In Study 2a, cosine distance was computed using the accuracy and arousal levels of different emotions; in Study 2b, to better capture participants’ ability to distinguish the intended emotion from other possible interpretations, we computed a discrimination score for each video, defined as the difference between the rating for the intended emotion and the mean rating across the remaining seven labels. This measure provides a more sensitive index of emotion-specific recognition than raw scores on the intended label. We then calculated cosine distances using mean discrimination score and arousal ratings.

Since the accuracy for neutral emotion was exceptionally high—resulting in an amplitude of differences that obscured variations among other emotions—the neutral emotion was excluded from the main visualization. The results for all eight emotions (including neutral) are provided in Supplementary Table 2. As shown in Figs. 4(a) and 4(b), guilt and shame exhibited the highest similarities in both studies, likely reflecting that they share overlapping expressive and cognitive features \cite{tangney2003}. Embarrassment also showed high similarity with guilt and shame, which is consistent with prior findings that these self-conscious emotions all arise from self-evaluation against moral or social standards and therefore involve comparable facial and bodily expressions \cite{bastin2016,tangney1996}.

For arousal ratings, one-way repeated-measures ANOVAs revealed a significant main effect of emotion type in both studies. In Study~2a, excluding three participants who only finished one part, the main effect of emotion type was significant (\textit{F}(4.560, 159.603) = 33.29, \textit{p}  $<$ .001, \textit{$\eta_p^2$} = 0.49). Post hoc comparisons indicated that neutral videos were rated significantly lower in arousal than all other emotions (\textit{ps}  $<$ .001). In Study~2b, because a considerable number of participants completed only one video set, we conducted separate one-way repeated-measures ANOVAs for each subset of participants corresponding to the two video sets. Results from the two subsets yielded consistent results: similar to Study~1a, the main effect of emotion type was significant (set~1: \textit{F}(3.411, 57.991) = 52.396, \textit{p} $<$ .001, \textit{$\eta_p^2$} = 0.76; set~2: \textit{F}(3.703, 42.885) = 62.796, \textit{p} $<$ .001, \textit{$\eta_p^2$} = 0.79), with neutral videos again rated significantly lower than all other emotions (\textit{ps} $<$.001). Thus, across both studies, the seven emotional expressions were consistently perceived as more arousing than the neutral expression. This pattern aligns with well-documented findings that emotional stimuli, whether positive or negative, typically evoke stronger arousal than neutral stimuli \cite{kensinger2006,kuppens2013,mattek2017,yao2017}.

\subsubsection {Comparing the effectiveness of emotional expressions between robots and humans}
Having examined the recognition accuracy of each model’s emotional expressions, we next assessed the similarity between human and robot emotional expressions using representational similarity analysis (RSA) with cosine distance~\cite{devereux2013} . Specifically, in Study~2a, cosine distances were computed based on accuracy rates and arousal ratings; in Study~2b, discrimination scores and arousal ratings were used instead.

As shown in Figs.~4(c) and Fig.~4(d), the difference values between the two robot videos and the four selected human videos were below 0.02 in both studies, indicating highly similar expressive patterns. Furthermore, the differences between the two robot models (Models~35 and~36) and the four selected human videos were generally lower than the overall mean difference across all models. To further examine whether the emotional performance of the robot models was more similar to the selected human models than to the other human models, we compared the cosine distances between each robot model and the four selected human models versus the remaining 30 human models using a bootstrap resampling procedure (10{,}000 iterations, one-tailed test) to account for unequal sample sizes and potential non-normality.

In Study~2a, both Robot Model~35 ($M_{\text{selected}} = 0.00844$, $M_{\text{other}} = 0.01335$, $\Delta M = 0.00491$; Cohen’s $d = 0.79$, 95\% CI $[0.50, 1.18]$, $p_{\text{Bonferroni}} < .001$) and Robot Model~36 ($M_{\text{selected}} = 0.00656$, $M_{\text{other}} = 0.01210$, $\Delta M = 0.00554$; Cohen’s $d = 0.93$, 95\% CI $[0.61, 1.33]$, $p_{\text{Bonferroni}} < .001$) showed significantly smaller differences to the selected subset than to the remaining 30 human models. A similar pattern was observed in Study~2b (Robot Model~35: $M_{\text{selected}} = 0.01015$, $M_{\text{other}} = 0.02273$, $\Delta M = 0.01258$; Cohen’s $d = 1.05$, 95\% CI $[0.81, 1.42]$, $p_{\text{Bonferroni}} < .001$; Robot Model~36: $M_{\text{selected}} = 0.01428$, $M_{\text{other}} = 0.02652$, $\Delta M = 0.01225$; Cohen’s $d = 1.06$, 95\% CI $[0.71, 1.51]$, $p_{\text{Bonferroni}} < .001$). Overall, these results suggest that the robot models more closely resembled this effective subset of human models than the broader human sample, providing initial evidence for expressive similarity between robotic and human emotional expressions.

\begin{figure*}[!t]
  \centering
  \includegraphics[width=\textwidth]{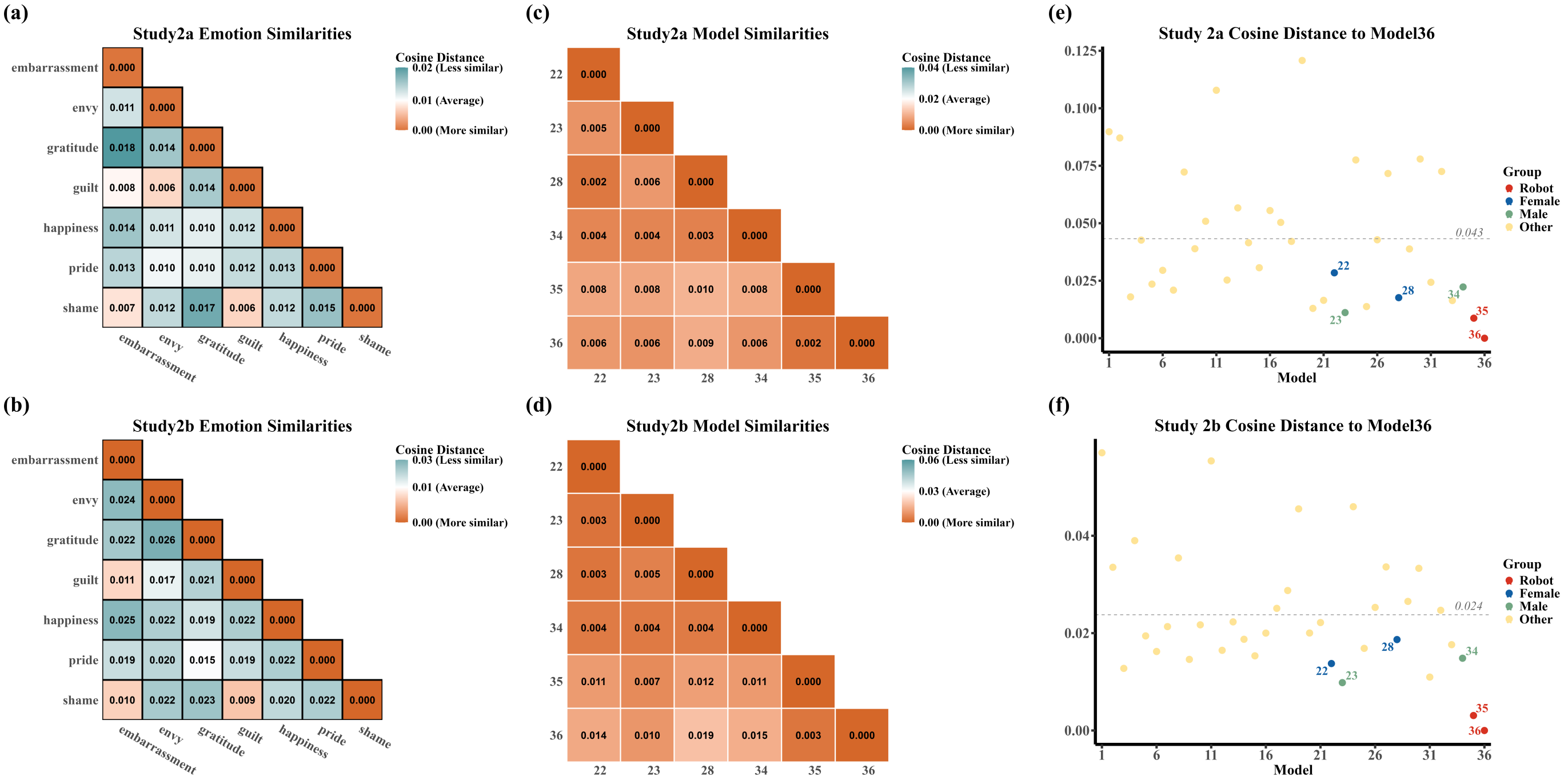}
  \caption{Differences between videos in Studies 2a and 2b. a \& b. Similarities among the eight emotions in Study 2a (a) and Study 2b (b). c \& d. Similarities among the six models in Study 2a (c) and Study 2b (d). These six models are a subset of the full 36-model version, with the figure adopting the same color scheme as the 36-model version. e \& f. Cosine distances between model 36 and the other 35 models. Each dot represents a single model, and the dashed line indicates the mean Cosine distance across all models.}
  \label{Figure 4}
\end{figure*}

While the global analysis suggested relatively small differences among the selected models, the specific patterns of variation within this subset remained unclear. We therefore conducted more targeted comparisons focusing on the six selected models. In Study~2a, participants’ emotion-type judgments were binarized by coding selections of the intended emotion label as~1 and all other choices as~0. Because these binary outcomes were repeatedly assessed across multiple models, we first applied related-samples Cochran’s $Q$ tests to examine overall model differences for each emotion. When a significant $Q$ statistic was observed, post-hoc pairwise McNemar tests with Bonferroni correction were conducted to identify specific model-level contrasts.

\begin{table}[!t]
% 1. 标题在上方，符合 IEEE Title Case 规范
\caption{Bonferroni-Corrected $p$ Values From Paired McNemar Tests in Study 2a\label{tab:study2a}}
\centering

% 2. 调整行高系数，使单元格高度更舒适
\renewcommand{\arraystretch}{1.3}

\begin{tabular}{|l|c|c|c|c|c|}
\hline
\textbf{Emotion} & \textbf{Model} & \textbf{model22} & \textbf{model23} & \textbf{model28} & \textbf{model34} \\ \hline

\multirow{2}{*}{embarrass} & model35 & 1.000 & 1.000 & 1.000 & 0.436 \\ \cline{2-6}
                           & model36 & 1.000 & 1.000 & 1.000 & 0.997 \\ \hline

\multirow{2}{*}{envy}      & model35 & 1.000 & 1.000 & 1.000 & 1.000 \\ \cline{2-6}
                           & model36 & 1.000 & 1.000 & 1.000 & 1.000 \\ \hline

\multirow{2}{*}{gratitude} & model35 & 0.238 & 1.000 & 0.238 & 0.115 \\ \cline{2-6}
                           & model36 & 1.000 & 1.000 & 1.000 & 1.000 \\ \hline

\multirow{2}{*}{guilt}     & model35 & \textbf{0.033} & 0.398 & 1.000 & 1.000 \\ \cline{2-6}
                           & model36 & \textbf{0.034} & 0.650 & 0.618 & 1.000 \\ \hline

\multirow{2}{*}{happy}     & model35 & 1.000 & 1.000 & 1.000 & 1.000 \\ \cline{2-6}
                           & model36 & 0.141 & 1.000 & \textbf{0.039} & 0.398 \\ \hline

\multirow{2}{*}{pride}     & model35 & 1.000 & 1.000 & 1.000 & 1.000 \\ \cline{2-6}
                           & model36 & 1.000 & 1.000 & 1.000 & 1.000 \\ \hline

\multirow{2}{*}{shame}     & model35 & 1.000 & 1.000 & 1.000 & 1.000 \\ \cline{2-6}
                           & model36 & 1.000 & 1.000 & 1.000 & 1.000 \\ \hline

\multirow{2}{*}{neutral}   & model35 & 1.000 & 1.000 & 1.000 & 1.000 \\ \cline{2-6}
                           & model36 & 1.000 & 1.000 & 1.000 & 1.000 \\ \hline
\end{tabular}
\end{table}

Results indicated significant differences among the six models for gratitude, guilt, and happiness (gratitude: $Q(5) = 21.40$, $p < .001$; guilt: $Q(5) = 23.62$, $p < .001$; happiness: $Q(5) = 22.64$, $p < .001$). No significant differences were observed for the remaining emotions ($ps > .05$). In the post-hoc McNemar tests, we specifically examined contrasts between the two robotic models (Models~35 and~36) and the other models (see Table I). For guilt, Model~22, the poorest-performing model, differed significantly from both Model~35 ($p_{\text{Bonferroni}} = .033$) and Model~36 ($p_{\text{Bonferroni}} = .034$). For happiness, Model~28, the best-performing model, differed significantly from Robot Model~35 ($p_{\text{Bonferroni}} = .039$). All other pairwise comparisons were non-significant ($ps_{\text{Bonferroni}} > .05$).

In Study~2b, all six performers were assessed within the second subset of stimuli, ensuring that their data were appropriate for repeated-measures analysis. One-way repeated-measures ANOVAs were then conducted separately for each of the eight emotions using the discrimination scores (see Table~II). No significant differences were observed among models for embarrassment ($F(5, 155) = 2.129$, $p = .065$, $\eta_p^2 = 0.064$) or neutrality ($F(3.179, 101.728) = 1.776$, $p = .153$, $\eta_p^2 = 0.053$). In contrast, significant main effects were found for gratitude ($F(3.911, 121.248) = 4.794$, $p = .001$, $\eta_p^2 = 0.134$), happiness ($F(3.152, 100.848) = 9.574$, $p < .001$, $\eta_p^2 = 0.230$), envy ($F(3.792, 121.353) = 5.197$, $p < .001$, $\eta_p^2 = 0.140$), guilt ($F(5, 160) = 2.459$, $p = .035$, $\eta_p^2 = 0.071$), shame ($F(3.749, 119.952) = 3.151$, $p = .019$, $\eta_p^2 = 0.090$), and pride ($F(2.359, 75.486) = 4.919$, $p = .007$, $\eta_p^2 = 0.133$).

Post-hoc comparisons indicated that for envy, guilt, and pride, there were no significant differences between the two robot videos and the human videos. For gratitude, Robot Model~36 performed significantly worse than Model~22 ($p = .018$). For happiness, Robot Model~36 performed significantly worse than Model~22 ($p < .001$), Model~28 ($p < .001$), and Model~34 ($p = .002$). This relatively poor performance may be attributable to its red color. As red is often associated with anger \cite{loffler2018}, it may interfere with the accurate perception of positive emotions. For shame, Robot Model~35 performed significantly worse than Model~22 ($p = .028$).

\begin{table}[!t]
% 1. 标题及标签
\caption{Bonferroni-Corrected $p$ Values From Repeated-Measures ANOVAs in Study 2b\label{tab:p_values}}
\centering

% 2. 关键：调整行高系数（1.3通常效果最好，不至于太空旷）
\renewcommand{\arraystretch}{1.3}

\begin{tabular}{|l|c|c|c|c|c|}
\hline
\textbf{Emotion} & \textbf{Model} & \textbf{model22} & \textbf{model23} & \textbf{model28} & \textbf{model34} \\ \hline

\multirow{2}{*}{embarrass} & model35 & 0.727 & 1.000 & 1.000 & 1.000 \\ \cline{2-6}
                           & model36 & 1.000 & 1.000 & 1.000 & 1.000 \\ \hline

\multirow{2}{*}{envy}      & model35 & 1.000 & 0.181 & 1.000 & 0.126 \\ \cline{2-6}
                           & model36 & 1.000 & 0.113 & 1.000 & 0.271 \\ \hline

\multirow{2}{*}{gratitude} & model35 & 0.770 & 1.000 & 0.861 & 1.000 \\ \cline{2-6}
                           & model36 & \textbf{0.018} & 1.000 & 1.000 & 1.000 \\ \hline

\multirow{2}{*}{guilt}     & model35 & 1.000 & 1.000 & 1.000 & 0.196 \\ \cline{2-6}
                           & model36 & 1.000 & 1.000 & 1.000 & 1.000 \\ \hline

\multirow{2}{*}{happy}     & model35 & 0.155 & 1.000 & 0.070 & 1.000 \\ \cline{2-6}
                           & model36 & \textbf{$<$ 0.001} & 0.429 & \textbf{$<$ 0.001} & \textbf{0.002} \\ \hline

\multirow{2}{*}{pride}     & model35 & 1.000 & 0.111 & 1.000 & 1.000 \\ \cline{2-6}
                           & model36 & 1.000 & 0.494 & 1.000 & 1.000 \\ \hline

\multirow{2}{*}{shame}     & model35 & \textbf{0.028} & 1.000 & 0.553 & 0.598 \\ \cline{2-6}
                           & model36 & 0.410 & 1.000 & 1.000 & 1.000 \\ \hline

\multirow{2}{*}{neutral}   & model35 & 0.818 & 1.000 & 1.000 & 1.000 \\ \cline{2-6}
                           & model36 & 0.448 & 1.000 & 0.275 & 1.000 \\ \hline
\end{tabular}
\end{table}

Taken together, these findings indicate that robotic social emotion expressions were broadly comparable to those of humans, performing better than the weakest human exemplars while falling short of the strongest performers.

\section{Study 3: Social Function of Robot Emotional Expression Videos\\ }
Based on Studies 1 and 2, we found that robotic social emotion expressions could be recognized and evaluated in a manner comparable to those of humans. However, it remains unclear whether these expressions can influence people’s perceptions and behaviors during real interactions. Study 3 therefore examined whether robotic social emotion expressions, when embedded in an actual interaction scenario, could produce effects comparable to those of human expressions. This study was preregistered on the Open Science Framework (OSF; \url{https://archive.org/details/osf-registrations-a8ngx-v1}).

\subsection{Participants}
Based on a G*Power (version 3.1.9.7) estimation ($f = 0.2$, $\alpha = 0.05$, $1 - \beta = 0.95$, one group)\cite{faul2007}, we determined the minimum required sample size to be 55 participants. To account for potential invalid data collected online, we recruited 104 participants in total (56 males, 48 females; $\textit{M}_{\text{age}} = 22.11$, $\textit{SD}_{\text{age}} = 2.37$). After excluding nine participants due to program errors, one due to abnormal response time, and one due to incomplete data, the final valid dataset comprised 93 participants.

All participants provided informed consent and received compensation upon completing the study. The protocol was approved by the Ethics Committee of Beijing Normal University.

\subsection{Material}
In this study, we used selected emotional videos and human photographs. Based on previous analyses, we selected emotional videos from two robot models (35 and 36), two female models (22 and 28), and two male models (23 and 34). For the human photographs, we used images collected in our prior experiments conducted in 2021 (unpublished data), with all materials used under full participant consent and authorization.

\subsection{Procedure}
Study 3 employed a 2 × 2 within-subjects design, with partner type (robot vs. human) and emotional expression (emotion vs. no emotion) as within-subject factors. Participants first read the instructions and then completed three comprehension questions. They were informed that they would collaborate with different partners to complete several rounds of tasks. Each round consisted of two games: an identity guessing game and a token allocation game (see Fig. 5).

\begin{figure}[!t]
  \centering
  \includegraphics[width=\linewidth]{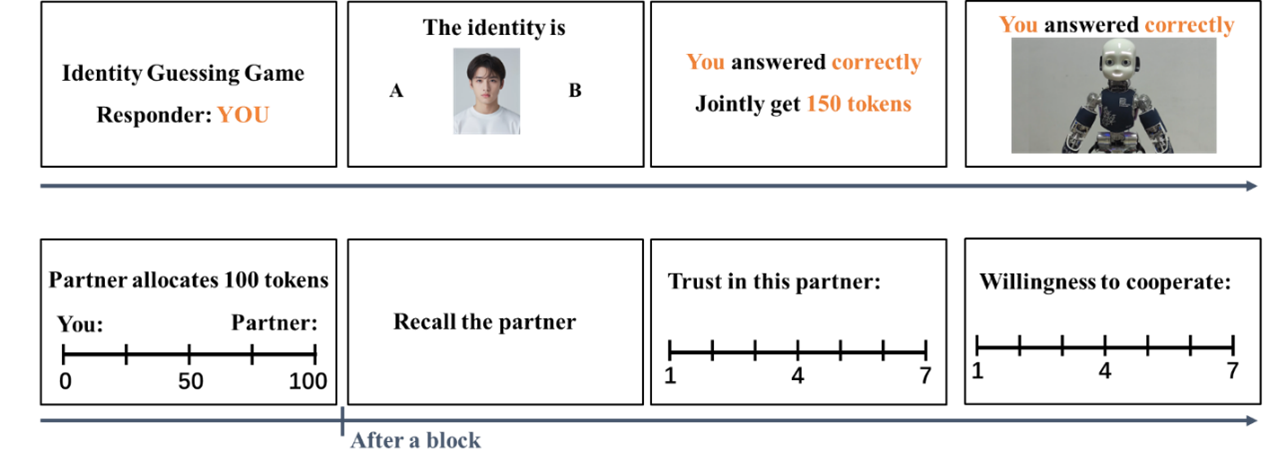}
\caption{The procedure of Study 3. For privacy concerns, the human portrait in this figure was generated by Liblib AI (\protect\url{https://www.liblib.art}). Labels A and B represent two distinct identity options.}

  \label{Figure 5}
\end{figure}

In the identity guessing game, the participant and the partner initially shared 100 tokens, and additional tokens could be earned through the game. On each trial, either the participant or the partner was randomly assigned as the responder, and information about who was responder was presented for two seconds. If the partner was the responder, the participant simply observed and waited for the result. If the participant was the responder, they were required to identify the person in the photograph and select one of the two available options. Two sets of response options were used: one contrasting liberal arts students with science students, and the other contrasting undergraduate students with graduate students. The choice of which option set to present and the left–right positioning of the options was randomized across trials. There was no time limit for making a choice. After the choice was made, both parties received feedback: a correct answer earned 50 reward tokens, whereas an incorrect answer earned none. The feedback was presented for 1.5 seconds, after which the participant watched a video depicting the partner’s emotional reaction. In the no-emotion-expression condition, neutral videos were displayed regardless of the feedback. In the emotion-expression condition, the displayed video corresponded to the specific scenario. Four scenarios were defined by the responder and the feedback: (a) partner answered correctly, (b) partner answered incorrectly, (c) participant answered correctly, and (d) participant answered incorrectly. These scenarios corresponded to the emotions of happiness, guilt, gratitude, and neutrality. These emotions were selected for both methodological and theoretical reasons. Methodologically, they could be directly manipulated through the responder (participant or partner) and the outcome (correct or incorrect), ensuring clear and controllable experimental conditions. They also covered essential affective valence dimensions: neutrality as a baseline, happiness and gratitude as positive social emotions, and guilt as a negative social emotion. Theoretically, we specifically focused on guilt and gratitude because they are representative social emotions directly involved in interpersonal exchanges centered on resource distribution and reciprocity. Guilt signals responsibility for causing loss or harm to others, whereas gratitude reflects appreciation for benefits received from others \cite{chang2015}. Both emotions play crucial roles in regulating cooperation and maintaining social cohesion, thereby offering critical insight into the functional role of social emotions in human–robot interaction.

Following the identity guessing game, the token allocation game began. In this game, participants were informed that 100 tokens from the identity guessing game would be allocated between themselves and the partner. The partner, serving as allocator, distributed the 100 tokens, and the participant, as recipient, could only accept the proposed allocation. The participant’s task was to predict how many tokens (0–100) the partner would allocate in that round, with no time limit. This prediction provided a direct measure of participants’ expectations regarding their partner’s allocation behavior, while avoiding interference between rounds caused by feedback on actual allocations.

The experiment consisted of 24 trials, distributed into four blocks. The order of blocks was randomized, and participants interacted with four partners in total. At the beginning of each block, participants were told whether their upcoming partner was human or robot. The gender of the two human partners assigned to each participant was randomly determined, and they were of the same gender but represented by different models. The two robot partners differed in color (white/red). Within both the human and robot sets, the emotional-expression condition (emotion vs. no emotion) was also randomly assigned. All partner behaviors were preprogrammed and controlled by the computer.

Each block contained six trials: two trials in which the participant answered correctly, two trials in which the partner answered incorrectly, one trial in which the participant answered incorrectly, and one trial in which the partner answered correctly. Because gratitude and guilt were the focal social emotions, the number of trials corresponding to them was slightly greater.

At the end of each block, participants were asked to recall their partner’s behavior during the preceding trials and to rate (a) the extent to which they trusted the partner and (b) the extent to which they were willing to continue cooperating with the partner, on a 7-point scale (1 = not at all, 7 = very much). After completing these ratings, participants were paired with a new partner and proceeded to the next block.

Upon completing the experimental tasks, participants provided demographic information and completed several questionnaires. Specifically, they completed the Social Value Orientation Scale (SVO) \cite{murphy2011}, a six-item version that assesses prosocial, individualistic, or competitive orientations based on resource-allocation choices. To assess their attitudes toward robots, participants completed the Negative Attitudes toward Robots Scale (NARS) \cite{nomura2006}, which includes three subscales: negative attitudes toward human–robot interaction, negative attitudes toward the social influence of robots, and positive attitudes toward emotional interaction with robots (reverse scored). The NARS uses a 5-point Likert scale, with higher scores indicating more negative attitudes. Participants also completed the Human–Computer Interaction Anxiety Scale (HCIAS) \cite{wang2022}, which measures four types of anxiety: AI learning anxiety, job replacement anxiety, technological illiteracy anxiety, and AI configuration anxiety. It uses a 7-point Likert scale, with higher scores reflecting greater anxiety. Finally, participants reported their subjective knowledge of AI using the Subjective AI Knowledge Scale \cite{chiu2021}, a 5-point Likert measure.

\subsection{Results}
\subsubsection {Predicted allocation amounts}
We analyzed participants’ predicted allocation amounts using a linear mixed-effects model. Fixed effects included emotional expression, partner type, and answer scenario, as well as all two-way interactions among these factors. Participant gender was included as a covariate. Questionnaire measures (SVO, NARS, HCIAS, and the Subjective AI Knowledge Scale) were initially included as covariates but were excluded from subsequent analyses because they did not affect the results.

The main effect of partner type was not significant ($\beta = 1.52$, $\textit{SE} = 1.45$, $t(95.62) = 1.05$, $p = .297$; see Fig.~6(a)). Similarly, the interaction between partner type and emotional expression was not significant ($p = .894$; see Fig.~6(b)), nor was the interaction between partner type and answer scenario ($ps \ge .274$).

In contrast, there was a significant main effect of answer scenario (see Fig.~6(c)). Participants expected the highest reward allocation when they answered correctly ($\beta = 12.71$, $\textit{SE} = 1.77$, $t(98.21) = 7.19$, $p < .001$), followed by when the partner answered incorrectly ($\beta = 6.65$, $\textit{SE} = 1.68$, $t(96.34) = 3.96$, $p < .001$), then when the partner answered correctly ($\beta = 3.96$, $\textit{SE} = 1.51$, $t(94.06) = 2.62$, $p = .010$). The lowest allocation was observed when participants themselves answered incorrectly (baseline condition). These results confirm that the task manipulation was effective and that participants correctly understood the rules.

\begin{figure*}[!t]
  \centering
  \includegraphics[width=\textwidth]{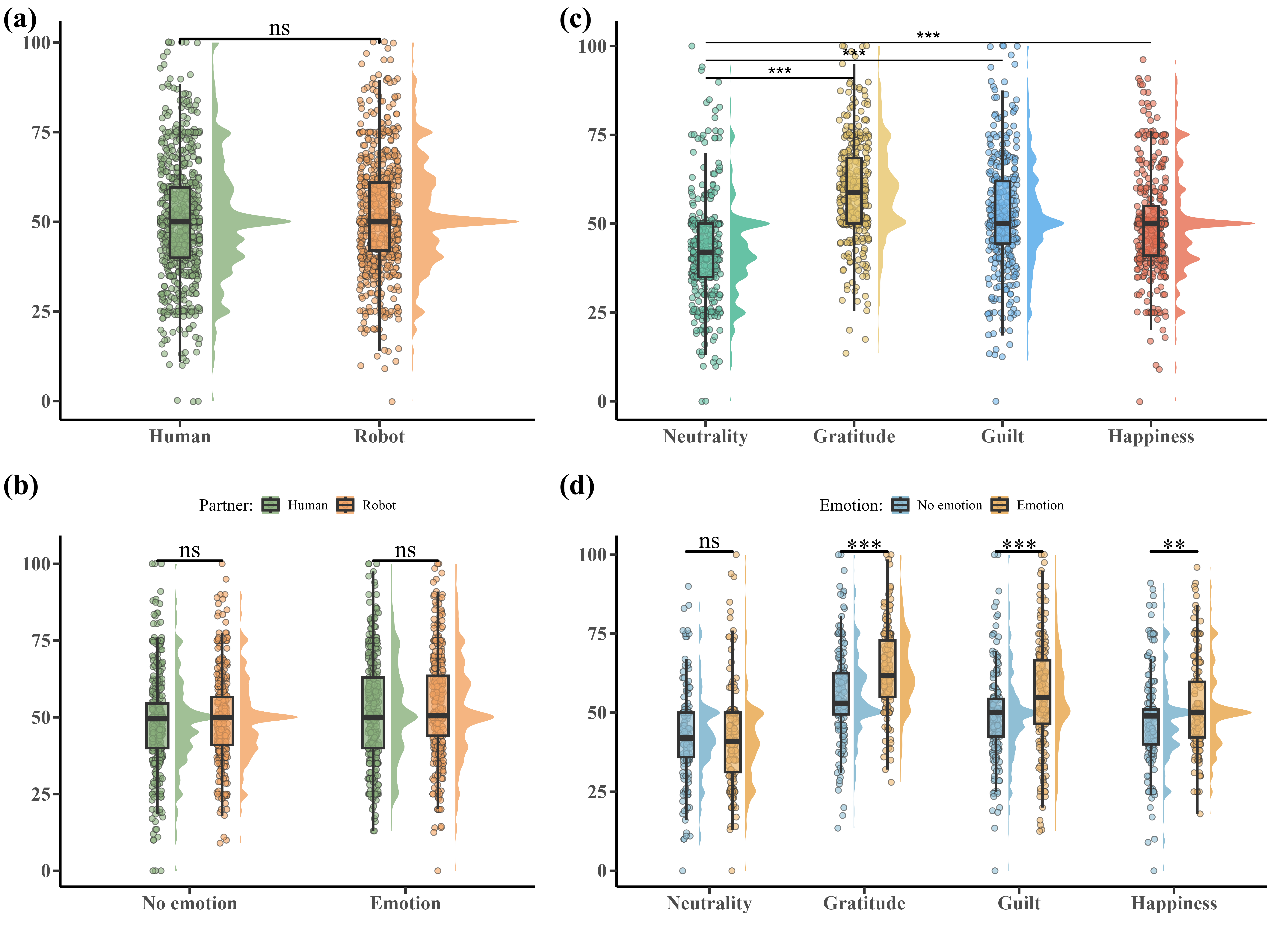}
  \caption{Results of allocation amount. a. Main effect of partner type. b. Interaction between partner type and emotion. c. Main effect of answer scenario. d. Interaction between answer scenario and emotion.}
  \label{Figure 6}
\end{figure*}

There was also a significant interaction between emotional expression (emotion vs.\ no emotion) and answer scenario (self-correct, self-incorrect, partner-correct, partner-incorrect). Specifically, compared with the no-emotion condition in self-incorrect trials, predicted allocations were significantly higher in the emotion $\times$ self-correct ($\beta = 8.11$, $\textit{SE} = 1.52$, $t(105.53) = 5.71$, $p < .001$), emotion $\times$ partner-incorrect ($\beta = 7.29$, $\textit{SE} = 1.66$, $t(97.92) = 4.40$, $p < .001$), and emotion $\times$ partner-correct trials ($\beta = 5.40$, $\textit{SE} = 1.65$, $t(98.61) = 3.28$, $p = .001$). This pattern suggests that the effect of emotional expression on expected allocations was moderated by the specific answer scenario.

Post hoc simple-effects analyses (see Fig.~6(d)) further clarified this interaction. Using the \texttt{emmeans} package with Bonferroni correction, we compared predicted allocations between the emotion and no-emotion conditions within each answer scenario. In the neutral context, predicted allocations did not differ significantly between conditions ($\beta = -1.19$, $\textit{SE} = 1.30$, $t(93.70) = -0.92$, $p = .362$). However, in the gratitude, guilt, and happiness contexts, predicted allocations were significantly higher in the emotion condition than in the no-emotion condition (gratitude: $\beta = -7.51$, $\textit{SE} = 1.18$, $t(94.10) = -6.39$, $p < .001$; guilt: $\beta = -6.10$, $\textit{SE} = 1.22$, $t(93.40) = -5.01$, $p < .001$; happiness: $\beta = -4.21$, $\textit{SE} = 1.43$, $t(94.20) = -2.94$, $p = .004$). The strongest effect was observed in the gratitude condition.

Both  ANOVA results (see Supplementary Materials) and Bayesian factor analyses converged in support of these effects. Bayes factor analyses using the \texttt{lmBF} function in \textsf{R} provided decisive evidence for the main effect of emotional expression ($\textit{BF}_{10} = 358{,}273.50$) and answer scenario ($\textit{BF}_{10} = 1.99 \times 10^{59}$), as well as for their interaction ($\textit{BF}_{10} = 550.60$). In contrast, there was strong evidence against the Partner $\times$ Emotion interaction ($\textit{BF}_{10} = 0.09$), the Partner $\times$ Answer interaction ($\textit{BF}_{10} = 0.01$), and the three-way interaction ($\textit{BF}_{10} = 0.02$). For the main effect of Partner, the Bayes factor suggested data insensitivity ($\textit{BF}_{10} = 0.53$).

Taken together, these findings indicate that while partner type did not influence predicted allocations, both emotional expression and answer scenario exerted robust effects. Most importantly, emotional expressions by human and robot partners produced equivalent outcomes, suggesting that robotic emotional displays were as effective as human displays in shaping participants’ expectations of allocation.

\subsubsection {Trust and cooperation}
We next analyzed participants’ reported trust and willingness to cooperate using two separate linear mixed-effects models. Fixed effects included emotional expression, partner type, and their interaction, with participant gender entered as a control variable.

For trust, there was a significant main effect of emotional expression (see Fig.~7(a)): participants reported significantly higher trust toward partners in the emotion condition than in the no-emotion condition ($\beta = 1.04$, $\textit{SE} = 0.14$, $t(181.71) = 7.63$, $p < .001$). The main effect of partner type was not significant ($\beta = 0.15$, $\textit{SE} = 0.16$, $t(164.04) = 0.95$, $p = .342$). Importantly, the interaction between emotional expression and partner type was significant ($\beta = -0.49$, $\textit{SE} = 0.18$, $t(93.00) = -2.78$, $p = .007$; see Fig.~7(b)). Post hoc analyses showed that under the no-emotion condition, trust ratings did not differ between human and robot partners ($\beta = -0.15$, $\textit{SE} = 0.16$, $t(165.82) = -0.95$, $p = .344$). Under the emotion condition, however, participants reported significantly greater trust in human partners compared with robot partners ($\beta = 0.34$, $\textit{SE} = 0.16$, $t(165.82) = 2.17$, $p = .032$).

\begin{figure*}[!t]
  \centering
  \includegraphics[width=\textwidth]{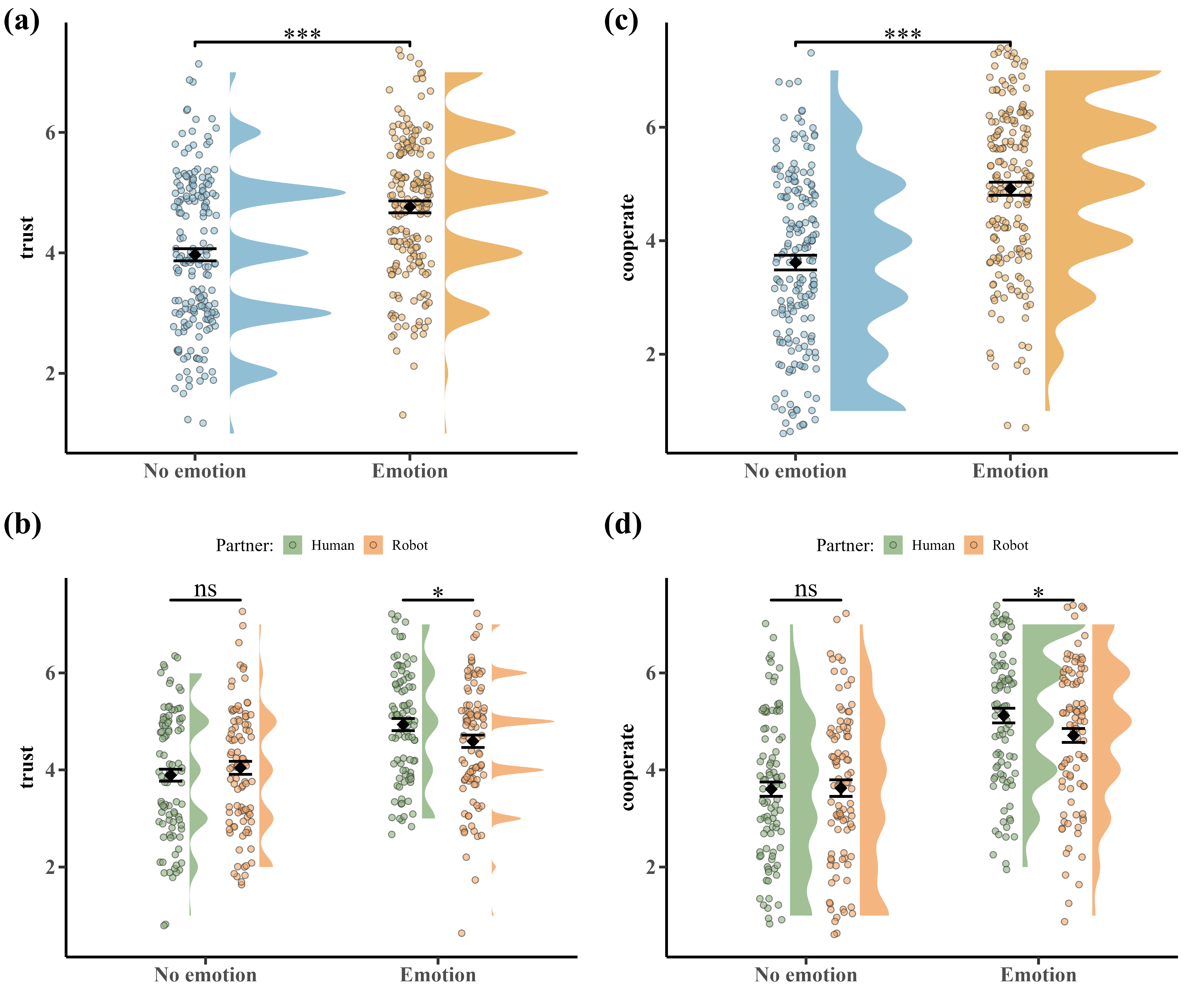}
  \caption{Results of trust and willingness to cooperate. a. Main effect of emotion on trust. b. Interaction between emotion and partner type on trust. c. Main effect of emotion on willingness to cooperate. d. Interaction between emotion and partner type on willingness to cooperate.}
  \label{Figure 7}
\end{figure*}

A similar pattern emerged for willingness to cooperate. There was a significant main effect of emotional expression (see Fig.~7(c)): participants reported higher willingness to cooperate in the emotion condition than in the no-emotion condition ($\beta = 1.52$, $\textit{SE} = 0.19$, $t(167.70) = 8.19$, $p < .001$). The main effect of partner type was not significant ($\beta = 0.02$, $\textit{SE} = 0.19$, $t(167.04) = 0.12$, $p = .908$). However, the interaction between emotional expression and partner type was significant ($\beta = -0.43$, $\textit{SE} = 0.21$, $t(93.00) = -2.01$, $p = .048$; see Fig.~7(d)). Post hoc analyses revealed that under the no-emotion condition, willingness to cooperate did not differ between human and robot partners ($\beta = -0.02$, $\textit{SE} = 0.19$, $t(168.86) = -0.12$, $p = .909$). In contrast, under the emotion condition, participants reported significantly greater willingness to cooperate with human partners compared to robot partners ($\beta = 0.41$, $\textit{SE} = 0.19$, $t(168.86) = 2.19$, $p = .030$).

\subsection{Discussion}
Emotions do not merely represent internal affective experiences; rather, they are adaptive mechanisms that regulate social life and guide interpersonal behavior. From this functional perspective, the present research examined whether robots can not only display but also functionally reproduce human-like social emotions. Across three studies, we developed a novel cross-agent video database encompassing both human and robotic social emotion expressions (Study 1), and systematically evaluated whether these expressions could elicit human-like perceptual (Study 2) and social effects (Study 3).

Study 2 demonstrated that robotic social emotion expressions, which were generated through the coordination of facial and bodily movements in Study 1, could be recognized by human observers with an accuracy comparable to that of many human expressions. This finding suggests that when a robot’s expressive design integrates multiple modalities and context-appropriate dynamics, its social emotion expressions become perceptually interpretable in much the same way as human ones see also 3.

Study 3 extended this inquiry from perception to function, testing whether robotic social emotion expressions could influence participants’ expectations and social evaluations in a trust-related context. Both human and robotic expressions significantly increased participants’ expected allocation amounts, suggesting that robotic emotions can shape intuitive behavioral expectations in a human-like manner. The behavioral index of predicted allocations reflects relatively spontaneous and indirect forms of trust—responses that arise from immediate, affect-driven appraisals of a partner’s emotional feedback \cite{evans2009}. However, this functional parallel did not fully extend to explicit, declarative judgments: although both human and robotic emotions enhanced self-reported trust and willingness to cooperate, participants consistently expressed greater trust toward human partners.

In short, the findings from Study 3 suggest that robotic social emotion expressions can elicit human-like functional responses, but explicit judgments reveal residual biases. This divergence between implicit and explicit behavioral measures suggests an asymmetry not in functional capacity, but in perceived authenticity. In other words, participants appeared to consciously discount artificial emotions during explicit evaluation. According to costly signaling theory \cite{zahavi1997,gintis2001}, human emotional expressions are grounded in genuine physiological arousal and social costs that make them reliable signals, whereas robotic expressions—though perceptually convincing—may be construed as “cheap signals” lacking emotional commitment. This perception may have been further reinforced by algorithm aversion—a cognitive bias characterized by the tendency to underestimate artificial agents’ emotional sincerity \cite{rubin2025,yin2024,dietvorst2015}. Consequently, participants attributed less authenticity—and thus reported lower explicit trust—to robotic emotions, even though their implicit behavioral responses indicated functional equivalence to human expressions.

Theoretically, these findings advance a functional perspective on the evaluation of emotional artificial agents—moving beyond appearance-based similarity to the notion of functional proximity, that is, the extent to which robotic emotional expressions can evoke human-like social effects. This framework provides a conceptual bridge between perceptual recognition and social influence, suggesting that the success of robotic social emotions should be judged not only by their recognizability but also by their capacity to shape social dynamics in human–robot interaction. In doing so, the present work complements previous research emphasizing surface-level expressivity (e.g., facial realism) by highlighting the importance of social functionality as an evaluative criterion. Practically, our video database offers reusable, validated materials for future research on social emotions and human–robot interaction. More importantly, it provides empirical guidance for the design of emotionally intelligent robots capable of fostering trust, cooperation, and sustained engagement through context-sensitive, multimodal communication.

Several limitations warrant attention. First, the emotional materials were laboratory-generated videos that excluded vocal cues, which may have limited ecological validity. Future work could integrate multimodal stimuli—including tone, gaze, and speech dynamics—to approximate real-world interactions more closely 3. Second, our study examined only a single robot type with a fixed appearance and expressive style; different embodiments may evoke distinct social attributions. Third, future research could compare naturalistic video recordings with AI-synthetic emotional expressions to examine how authenticity and medium shape emotional perception and social influence. Moreover, the present study assessed only arousal rather than both valence and arousal, which are often jointly examined in emotion research \cite{cacioppo1999}. However, since valence was inherently captured by the categorical emotion-type judgments \cite{hamann2012} and the independence of these two dimensions remains debated \cite{kron2015}, this approach was considered appropriate for the current design, although future research should examine this issue further. Finally, although participants’ attitudes toward AI (e.g., NARS, HCIAS) did not significantly affect the results in the present research, future work could employ alternative or more nuanced measures (e.g., General Attitudes Toward Robots Scale) \cite{koverola2022} to determine whether individual differences in AI attitudes contribute to the observed divergence between implicit and explicit trust.

To sum up, the present findings highlight the importance of evaluating robotic emotional expressions not merely by their perceptual recognizability but by their functional proximity to human emotions—the extent to which they elicit human-like social outcomes. Methodologically, by integrating facial and bodily cues to generate robotic social emotions, the present work advances a more naturalistic and socially grounded approach to emotion design in robots. Conceptually, our results show that robotic social emotion expressions can achieve human-level effects on implicit behavioral measures of trust, marking a critical step toward functional equivalence. However, explicit self-reports of trust and cooperation still reveal a noticeable gap, possibly because such judgments are more susceptible to social cognitive biases. Future research should integrate both levels of assessment to delineate when and how artificial emotions can genuinely substitute for human ones in social interaction. Such an integrative framework will be essential for advancing the design of robotic emotional systems that not only appear expressive but also foster social relationships between humans and AI.

\section*{Acknowledgments}
This project has received funding from the Scientific and Technological Innovation (STI) 2030-Major Projects (2021ZD0200500), the National Natural Science Foundation of China (32441109, 32271092, 32130045, 32020103008), National Science and Technology Major Project of China (2025ZD0546202), the Beijing Major Science and Technology Project under Contract (Z241100001324005), and the Opening Project of the State Key Laboratory of General Artificial Intelligence (SKLAGI20240P06).

\vfill

\end{document}